%% file: main.tex
\RequirePackage[T1]{fontenc}
\documentclass[10pt,journal]{IEEEtran}
\usepackage[utf8]{inputenc}
\usepackage{graphicx,booktabs,array,url}
\usepackage[hidelinks]{hyperref}
\hypersetup{pdftitle={Multimodal ISAC: Principles, Simulation, and Design Lessons},pdfauthor={Xingqin Lin}}

\title{Multimodal ISAC: Principles, Simulation, and Design Lessons}
\author{Xingqin~Lin}
\begin{document}
\maketitle
\begin{abstract}
Multimodal integrated sensing and communication (ISAC) combines wireless measurements with observations from complementary sensors to inform decisions about the physical world. An additional modality is useful when it resolves relevant uncertainty before an action. Visibility, calibration, and processing delays shape that value. Acquisition, computation, and transport determine its cost. Connecting these factors is essential for systems that must sense, communicate, and act in changing environments. This article develops three tests: resolve ambiguity, arrive in time, and justify cost. An Isaac Sim--Sionna workflow aligns camera and radio observations for consistent comparisons. An unmanned aerial vehicle tracking study examines visibility, delay, calibration, and reporting quality. The results show why tracking gains and radio acquisition savings must be evaluated together with report correctness. Research directions connect these design principles to multimodal ISAC for physical artificial intelligence.
\end{abstract}
\raggedbottom
\clubpenalty=10000
\widowpenalty=10000
\input{body}

\input{references}
\end{document}

%% file: body.tex
\section{Introduction}
Integrated sensing and communication (ISAC) shares radio resources, signals, or infrastructure between sensing and communication~\cite{isac}. Its evolution within the 3rd Generation Partnership Project brings environmental sensing into cellular network design~\cite{isac_3gpp}, while a broader literature examines multimodal sensing--communication integration~\cite{synesthesia}. Applications such as monitoring unmanned aerial vehicles (UAVs), predicting blockage, and selecting beams need different information about their surroundings. The practical goal is to obtain the information that helps the network choose an appropriate action. UAV monitoring serves as a running example throughout this article to illustrate the concepts and results.

That information must be reliable and available when needed. Visibility and calibration affect what a sensor can reveal; processing and transport determine when its output reaches a controller. Studying these effects together requires optical and radio observations of the same changing environment. Isaac Sim provides scene motion and camera rendering~\cite{isaac}. Sionna's ray-tracing (RT) engine models radio-frequency (RF) propagation~\cite{rcs}. Coupling them provides a controlled setting in which to compare sensing, fusion, and communication choices under common geometry and timing.

\begin{figure*}[t]
\centering\includegraphics[width=\textwidth,trim=0 9pt 0 0,clip]{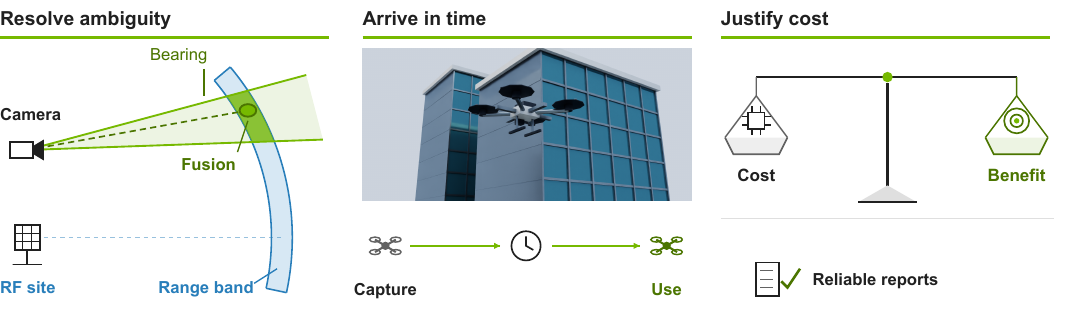}
\caption{Camera bearing and RF range constrain location (left). Fusion must deliver that information in time (center) and provide useful reports at an acceptable cost (right).}
\label{fig:framework}
\end{figure*}

This article makes three contributions. First, it develops a framework for assessing whether an observation resolves a relevant ambiguity, arrives in time, and justifies its cost. Second, it presents a joint optical--radio simulation workflow and explains how its fidelity should match the question being studied. Third, a tracking case study with controlled delay and calibration tests provides design lessons about visibility, delay, calibration, and reporting quality. The framework also guides observation selection, discovery, fusion placement, and validation. Figure~\ref{fig:framework} summarizes the three tests for useful fusion.

\section{Multimodal Sensing in ISAC}
Consider UAV monitoring near buildings. A camera measures image direction and appearance, while RF echoes provide propagation delay and motion through Doppler. Antenna arrays and multiple sites add direction and geometry. Combining a camera bearing with an RF range narrows the possible UAV positions. Range can also distinguish two UAVs that appear close together in an image but lie at different distances. The system must establish which observations describe the same UAV and account for reflected radio paths that can suggest a different location.

Information can be combined at several stages. In \emph{measurement fusion}, camera bearings and RF ranges jointly constrain a position through models of what the sensors measure. \emph{Feature fusion} combines intermediate image and radio representations before producing a detection or estimate. This can preserve weak evidence through the processing chain. Recent beam-prediction work combines image and radar features using uncertainty-aware dynamic fusion~\cite{dynamic_fusion}. \emph{Decision fusion} combines separately estimated tracks or actions. It exchanges compact outputs; retaining information about how those outputs were formed helps later stages reconsider uncertain associations. The choice of fusion stage depends on the information needed, available processing, and transport capacity.

Existing studies illustrate these different settings. DeepSense provides real sensing and communication measurements from several modalities~\cite{multimodal}. A prototype combines radio, inertial, and stereo-camera observations for localization, mapping, and beam management~\cite{radio_slam}, while camera-cooperative UAV ISAC addresses aerial sensing~\cite{camera_isac}. Their sensor conditions and objectives differ, so their gains answer different questions. Table~\ref{tab:modalities} summarizes common modalities and their practical tradeoffs.

The same observations can support both scene understanding and communication control. A camera bearing can narrow an RF search or refine a radio track. Radio range and motion can sustain tracking during a visual interruption. For UAVs that are communication endpoints, visual or positional information can predict current and future beams~\cite{drone_beam}. For passive UAV targets, tracking can guide further sensing or help predict blockage on another link. In each setting, the observation must reach the controller before the decision it supports.

A robot combining RF sensing with light detection and ranging (lidar) approaches a corridor junction. Lidar measures surfaces that can help distinguish a passage from a wall when radio reflections leave both explanations plausible. To combine the observations, the system converts lidar points and radio locations into a common map, so that they refer to the same physical positions. The map must be updated as obstacles move. The value of another point cloud then depends on the detail it adds, the time to process and transport it, and the robot's next action.

\begin{table*}[t]
\centering\footnotesize
\caption{Information, limitations, and costs of complementary modalities.}
\label{tab:modalities}
\setlength{\tabcolsep}{4pt}\renewcommand{\arraystretch}{1.12}
\begin{tabular}{@{}p{.11\textwidth}p{.24\textwidth}p{.29\textwidth}p{.29\textwidth}@{}}
\toprule
Modality & Information supplied & Remaining ambiguity or failure & Acquisition and processing costs\\\midrule
RF sensing & Delay, Doppler, array direction; multisite geometry & Multipath, clutter, weak echoes; finite waveform resolution & Radio resources, receiver processing, coordination\\
Color camera & Image direction, appearance, object detections & Single-view depth, occlusion, lighting, small targets, pose error & Capture, transport, detection, calibration\\
Lidar & Sampled three-dimensional surfaces and object shape & Occlusion, sparse distant returns, reflectivity, weather & Sensor power, point-cloud transport and registration\\
Motion/pose sensors & Ego-motion, orientation, short-term propagation & Drift and bias; no direct target identity & Sampling, synchronization, calibration and fusion\\\bottomrule
\end{tabular}
\end{table*}

\section{Three Tests for Useful Fusion}
Fusion turns observations into estimates and actions. An observation is useful when it resolves a relevant ambiguity, reaches the controller before the decision deadline, and justifies its total cost. These three tests organize the design choices below.

\subsection{Test 1: Resolve Ambiguity}
Calibration puts observations into a common geometric and temporal frame; association determines which UAV produced each detection. Camera projection, sensor poses, and timing alignment establish how image and radio measurements relate~\cite{calibration}. When two UAVs are close, a detection may be compatible with either track. Assigning it to at most one track avoids reusing the same evidence, while keeping alternative assignments lets later observations resolve the ambiguity. A confident detection can therefore coexist with uncertainty about which UAV it describes.

The pattern of sensor errors matters as well. Repeated images from a camera can share one orientation bias. Independent calibration information or an explicit model of that common error helps the tracker interpret their agreement. Cooperative RF observations can similarly share reflections that suggest a virtual target~\cite{cooperative_fusion}. Sensor placement affects another source of shared failure: a building can obstruct both a camera and a useful radio path. A different viewpoint can restore information, with synchronization and transport added to the design cost.

Fusion should also preserve relationships created during processing. A position inferred from an image using an RF track's range already includes that range. Combining the two estimates requires accounting for this shared input. Knowing which measurements contributed to an estimate helps determine how much new information it brings. Visual detections may be unavailable because the UAV is occluded or small in the image, or because the image is still being processed. RF measurements and prediction can sustain the track until further evidence arrives.

A non-detection can also carry information when the view is usable and image processing is complete. Suppose an RF track predicts a UAV inside a camera's field of view. If detection performance is well characterized for that target size and visibility, the absence of a compatible detection can reduce support for the hypothesis. Occlusion or a very small target makes the same absence weaker evidence. An unprocessed image has yet to provide a negative observation. A fusion policy could weight these cases using a visibility-dependent detection model, so that confidence reflects the chance of seeing the UAV under the capture conditions. Another view may then help decide whether an uncertain track is ready for delivery, even when it adds little position precision. Like a detection, this evidence refers to the image's capture time. Evaluation of such a policy should include missed targets and unmatched reports, along with the delay in delivering valid tracks.

\subsection{Test 2: Arrive in Time}
An image records the UAV at capture time. By the time a detection becomes available, the UAV has moved and radio observations may have updated the track. A delayed update compares the detected pixel with the predicted UAV position when the image was captured. Retaining recent states allows that earlier estimate to be corrected and the correction carried forward to the current track~\cite{oosm}.

Capture time identifies the state an observation describes; availability time determines which decisions it can influence. A detector processing an old image may leave newer frames waiting, so faster capture can increase observation age. Replacing waiting images favors freshness while giving up some observations. Accurate timestamps align the observation with the right past state, while retained history determines how late an update can still be used. The application deadline sets the useful time window.

The controller can schedule a fresh capture or prioritize a useful pending image to meet the decision deadline. When visual support is interrupted, it can use another RF observation, continue prediction with lower confidence, or defer the action according to the application requirement.

\subsection{Test 3: Justify the Cost}
A useful tracking service provides accurate positions and an appropriate number of reports. Suppose one UAV appears as two nearby tracks, both within a metre of its position. A display then suggests two UAVs, or a controller allocates resources twice. Matching each reference UAV to at most one report exposes the excess output. An unmatched report may have several causes; the key is to assess missing and excess reports alongside position error.

Once reporting and freshness requirements are met, the design can compare radio acquisition, computation, transport, and energy. A camera update may save RF measurements by resolving an ambiguity, while its processing and delivery consume other resources. The next acquisition should therefore depend on the information still needed, the decision deadline, and work already waiting. Evaluation should follow the complete path from sensing to the reports used by the application.

Together, the three tests guide which observation to acquire next. Additional observations can reduce independent measurement noise, while calibration or a new viewing direction addresses a persistent bias. A viewpoint that separates two predicted image locations can resolve an uncertain association. The action determines how much precision is worth acquiring: if all plausible UAV positions select the same sensing beam, another image has little immediate decision value. If they select different beams, a timely observation can resolve a consequential choice. An estimated UAV trajectory can similarly help predict blockage on a nearby communication link.

The acquisition budget must also cover discovery and recovery. Observations refining a known UAV may cover only a small part of the scene. In a design where RF detections initiate tracks and cameras refine them, RF search opportunities are needed for new arrivals. Periodic search can accompany updates of existing tracks. After an occlusion, finding a UAV again may take priority over improving its last position estimate. Evaluation can therefore include time to a usable initial report and recovery after interruptions, alongside the precision of established tracks.

\begin{figure*}[t]
\centering\includegraphics[width=\textwidth]{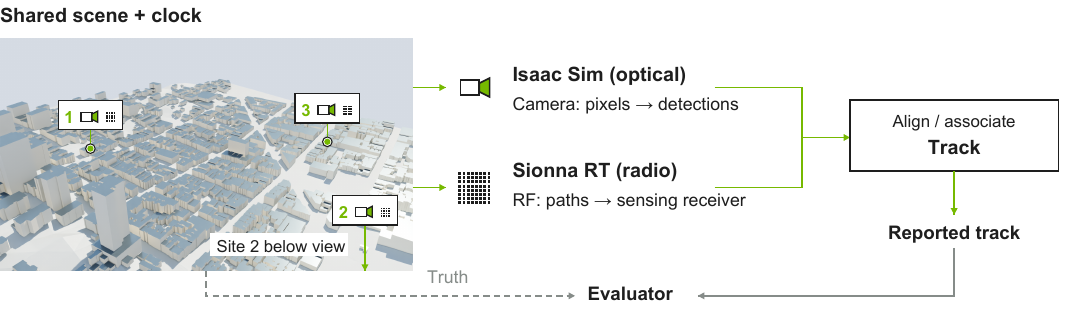}
\caption{Numbered camera/RF sites locate the case study in the shared scene. Optical and radio observations feed online tracking; ground truth supplies a separate evaluation reference.}
\label{fig:workflow}
\end{figure*}

\section{Consistent Multimodal Simulation}
A multimodal experiment needs different observations of the same physical events. Isaac Sim supplies scene geometry, motion, and camera images~\cite{isaac}. Sionna RT supplies radio propagation paths and target/background channel models~\cite{rcs}. These radio outputs feed waveform processing and sensing measurements. Coupling the tools makes it possible to study how a change in geometry, motion, or sensor placement affects both modalities (Fig.~\ref{fig:workflow}).

The integration shares scene state and timing while preserving each modality's physics. Optical materials control visible appearance; radio materials and scattering models control electromagnetic propagation. Simulation also records object identities and positions, from which reference image labels can be generated. Those labels show where UAVs appear in training images, while the recorded trajectories provide the reference for evaluating estimated tracks. Online fusion receives camera detections and RF measurements, performs association, and produces reports for the application.

The simulators must agree on scale, sensor positions and orientations, object motion, and time. Coordinate transformations express optical and radio observations in the same physical frame. Simple checks can verify the integration: a known landmark's projected pixel should match its rendered location, and a direct-path delay should match the distance between its endpoints. SimART provides a reusable platform for synchronizing robotics, radio propagation, link evaluation, and multimodal data collection~\cite{simart}. The emphasis in this article is the design and interpretation of comparisons: common geometry supports association, explicit timing supports deadline analysis, and acquisition and processing costs support resource comparisons.

The required fidelity follows from the question being studied. A geometric complementarity study needs reliable projection, visibility, and sensor alignment. A detector comparison also needs credible target appearance, optics, and image detail. Optical and radio observation models should each be validated against the behavior relevant to the experiment. This directs effort toward model errors that could change the result.

A timing study needs capture, processing, queue, and delivery models. A communication study also needs the controller or scheduler that uses the sensing output, together with the cost of obtaining and delivering it. The experiment can then follow an observation from acquisition to its effect on a sensing or communication decision. Matching model detail to that path makes the findings easier to interpret and transfer.

Section~V applies this workflow to camera-assisted UAV tracking. The case study examines complementary information, observation delay, calibration uncertainty, and the relationship between radio acquisition and reporting quality.

\section{UAV Tracking Case Study}
\subsection{Scenario and Metrics}
The example uses an urban San Francisco scene with three sensing sites separated by 500~m. Each site combines a camera with RF sensing of passive UAV targets. Approximately 100~MHz at 4~GHz is divided into three disjoint, roughly equal bands carrying positioning reference signals (PRS). A mission is one simulated surveillance run lasting about 8.2~s, with one to three UAVs or an empty scene. Processing and report delivery can finish after that sensing period. Each UAV has a small visual model and a target-scattering strength that is constant across viewing angles.

RF sensing is organized into 32-ms measurement blocks, each containing eight PRS transmission occasions. Dense RF uses every block. Fusion and the RF-only baseline with the same radio budget both use every third block; Fig.~\ref{fig:resources}, left, illustrates the resulting acquisition budgets. RF estimates are extracted from each acquired block, and cameras capture an image every 256~ms. RF measurements initiate tracks; positive camera detections refine them. Incorporating visibility-conditioned non-detections would extend this update. The tracker retains alternative associations and recent states so that delayed images can update capture-time estimates. A report requires an accepted RF or camera observation captured within roughly half a second of reporting, together with consistent radio or multiview confirmation and likely presence in the monitored region.

\begin{figure*}[t]
\centering\includegraphics[width=\textwidth]{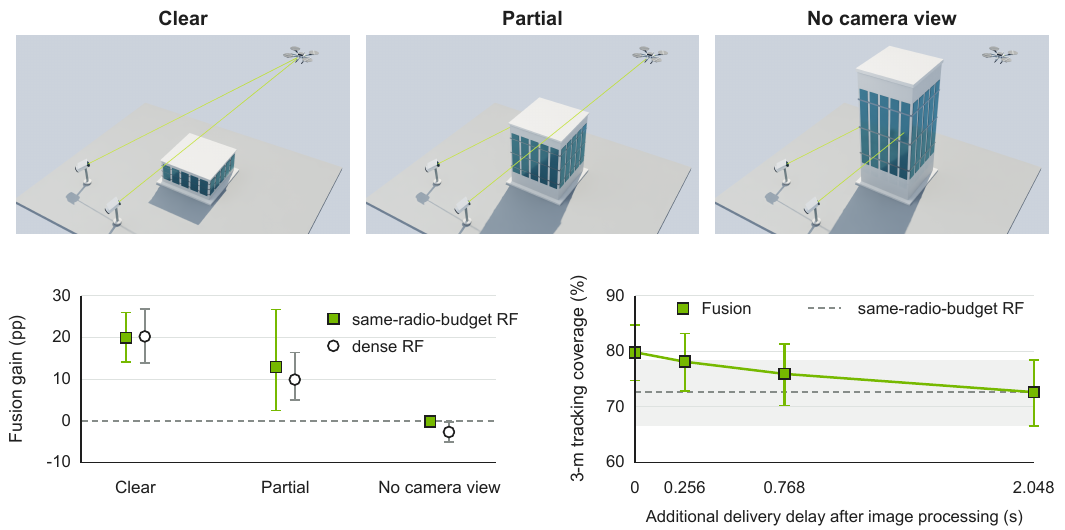}
\caption{Upper panels illustrate visibility conditions; lower panels show quantitative results. Bottom left: fusion 3-m tracking coverage minus the indicated RF reference, in percentage points (pp; paired 95\% intervals). Bottom right: 3-m tracking coverage versus additional delivery delay after image processing (95\% intervals). Shading marks the same-radio-budget RF interval.}
\label{fig:complementarity}
\end{figure*}

A 64-mission development set supported fusion-method development and selection of the yaw-uncertainty prior. The image detector and sensor-measurement models had been trained or fitted using earlier data. These components and settings were then held fixed while dense RF, same-radio-budget RF, and fusion were evaluated on 24 separate missions: 18 with UAVs and six empty. Each visibility group (clear, partial, or no camera view) contains six occupied missions, with three using constant-velocity motion and three using harmonic drift, which adds oscillations to a steady translation. Rendering settings partly vary with visibility, so the groups describe performance under the sampled conditions.

Tracking coverage measures how often a UAV receives a reported track within 3~m of its current position. Missing tracks count as failures, at most one report matches each UAV, and each occupied mission receives equal weight. The 1-m measure tests finer precision. These tolerances are benchmarks; an application would choose accuracy and freshness requirements from its geometry and the consequences of an incorrect decision.

Reporting is checked at each delivery event by matching reported positions one-to-one to eligible UAVs inside the monitored region at that time, using a 30-m tolerance. The wider tolerance identifies which UAV a report describes, while the 3-m measure assesses localization accuracy. A mission is counted as affected if any delivered report remains unmatched, including late completions. Fusion passes the reporting check when its number of affected missions is no larger than the number for RF using the same acquisition schedule. This set-based assessment accounts for excess outputs that average position error can hide~\cite{gospa}.

The 95\% intervals shown in the figures describe uncertainty in averages across missions under the sampled conditions. Each interval applies to its displayed mean or difference. For a coverage gain, fusion and RF are compared on the same missions, so the paired interval describes uncertainty in their mean difference. Error bars around one method's coverage describe uncertainty in that method's mean.

\subsection{Visibility and Sensor Complementarity}
Across all 18 occupied evaluation missions, including clear, partial, and no-camera-view conditions, fusion improves 3-m tracking coverage by 9.2 percentage points (pp) over dense RF (paired 95\% interval: 4.8--13.5~pp), while using roughly one third as many operational RF acquisitions. The two RF references answer different questions. Same-radio-budget RF measures what images add at a fixed radio acquisition rate. Dense RF tests whether images can compensate for RF observations omitted by fusion.

The benefit follows the available view (Fig.~\ref{fig:complementarity}, bottom left). Camera directions help in the clear and partially visible groups. When cameras cannot see the UAVs, additional acquisitions give dense RF an advantage over the sparsely acquired observations used by fusion. A controller can respond to reduced visual support by increasing RF acquisition, continuing prediction, or adjusting report confidence, according to the application requirement.

\subsection{Observation Age and Calibration}
The delay experiment replays the 48 occupied development missions with fixed image detections, radio observations, and queue policy. Each tracking job, processing an RF update or a group of camera observations, is assigned a modeled 20-ms processing time. The RF reference uses the same motion model, radio inputs, reporting rules, and per-job processing time; fusion processes additional image updates.

The horizontal axis in Fig.~\ref{fig:complementarity}, bottom right, is the additional delivery delay after image processing. Tracking coverage decreases across the tested delays. At the longest delay, image updates arrive outside the tracker's 2.048-s history and are discarded, so performance approaches RF-only tracking. A longer history could retain more late evidence, with additional state and association work. Its value would depend on whether a corrected track still reaches the application in time.

\begin{figure}[!ht]
\centering\includegraphics[width=\columnwidth]{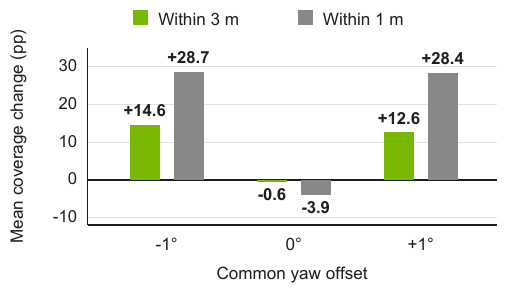}
\caption{Mean tracking-coverage difference between fusion retaining yaw uncertainty and fusion assuming exact yaw. Three yaw offsets are shown for both tolerances; positive values favor retained uncertainty.}
\label{fig:alignment}
\end{figure}

The calibration experiment (Fig.~\ref{fig:alignment}) compares fusion assuming exact camera yaw with fusion accounting for uncertainty in a persistent yaw error. The latter uses zero-mean uncertainty with a half-degree standard deviation, shared across cameras and images. The tracker accounts for yaw dependence within each track without jointly representing the resulting correlations between tracks. Both pipelines use the same rule for screening inconsistent detections; their accepted detections and profiled processing costs can differ.

\begin{figure*}[t]
\centering\includegraphics[width=\textwidth]{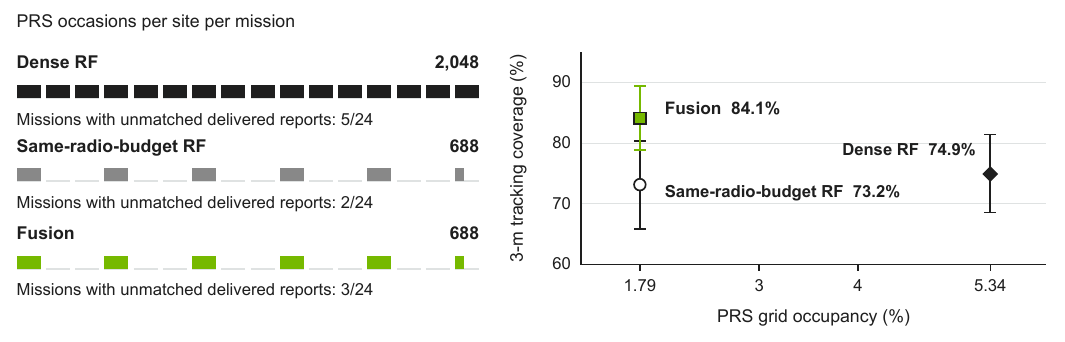}
\caption{Operational PRS occasions per site per mission and 3-m tracking coverage (95\% intervals over 18 occupied missions). Unmatched-report counts use all 24 missions.}
\label{fig:resources}
\end{figure*}

Figure~\ref{fig:alignment} compares the mean coverage changes at three yaw offsets for both the 1-m and 3-m tolerances. Modeling shared yaw uncertainty increases mean coverage at the two biased poses, with larger gains at the finer tolerance. At nominal yaw, 1-m coverage decreases by about 4~pp and 3-m coverage changes little. In this tested configuration, the model trades nominal precision for protection against calibration error. A surveillance service may favor a coarse but continuous track, whereas narrow-beam selection may value nominal precision more highly. The uncertainty model should reflect the errors that persist and the errors that matter for the action.

\subsection{Radio Savings and Reporting Quality}
The acquisition counts in Fig.~\ref{fig:resources} are PRS transmission occasions per site over one mission. The three sites use the same acquisition times in disjoint frequency bands. Relative to dense RF, operational acquisition falls by about two thirds, creating an opportunity to carry communication traffic. Plotted PRS occupancy uses the shared radio grid and excludes receiver training. Here, training means using target-free PRS captures to estimate background returns for subtraction before range and Doppler extraction. Charging the same calibration captures to dense RF and fusion for one mission changes the RF acquisition saving relative to dense RF from about two thirds to about two fifths. Reuse requires a validated calibration lifetime, with refresh after relevant changes in the background, waveform, or receiver. Camera processing and transport also contribute to total system cost. A communication scheduler would convert the available radio resources into delivered payload.

Reporting quality qualifies the saving. In the pilot, fusion produces unmatched deliveries in more missions than same-radio-budget RF and therefore fails the reporting screen (Fig.~\ref{fig:resources}, left). An application using that screen would reject this operating point despite its better average coverage and lower operational RF acquisition. This illustrates why resource savings must be assessed together with reporting quality. Larger trials would be needed to estimate how often these events occur in operation.

Figure~\ref{fig:resources}, right, shows higher mean coverage for fusion at lower operational radio occupancy than dense RF. Its 84.1\% pilot mean uses 18 occupied missions with measured tracker processing times. The roughly 80\% zero-added-delay point in Fig.~\ref{fig:complementarity}, bottom right, instead uses 48 occupied development missions with modeled tracker processing times.

\section{From Simulation to Deployment}
\subsection{Where Fusion Runs}
Fusion placement determines which information reaches the estimator, its delay, and its cost. Transporting raw images or radio observations to an edge processor preserves evidence for revisiting uncertain associations, while consuming link capacity and adding transmission and queueing delay. Local feature extraction reduces traffic. Exchanging tracks provides compact summaries for network coordination. Each choice should preserve the information needed by the receiving estimator, including uncertainty and any measurements already shared between estimates.

Local processing can serve a tight deadline; an edge or network processor can combine a broader view when transport and computing capacity permit it. Network sensing services~\cite{isac_3gpp} and cooperative processing~\cite{cooperative_fusion} therefore need observation times, coordinate references, and shared-input information across interfaces. Request and upload costs belong in the placement decision. The architecture should deliver the required information before the application acts.

\subsection{Validation}
Geometric calibration aligns sensor poses, projection models, and timestamps. Uncertainty calibration checks whether reported confidence agrees with observed errors. Validation can group held-out errors by visibility, observation age, and association ambiguity, then compare them with the reported uncertainty. The effect of confirmation appears in both incorrect reports that are delivered and valid tracks that are withheld. A stricter rule may suppress unmatched reports while delaying otherwise useful outputs. Reporting correctness and service availability therefore need to be assessed together when confidence determines whether to request another observation or authorize an action.

Joint calibration and tracking also require distinguishing sensor error from target motion. A displaced bearing may reflect errors in target position, camera orientation, timestamps, or association. During a short passage with little geometric change, several explanations may fit nearly equally well. Which variables can be distinguished depends on the measurement model and available motion~\cite{calibration}. Known landmarks, independently calibrated views, or changing range and bearing may add useful constraints. The UAV example keeps a fixed yaw-uncertainty model. Estimating the bias online would require enough information to separate its effect from motion and association errors. A different view can help resolve these competing explanations.

Field measurements should examine errors shared across views and tracks, together with conditions that weaken several modalities. Controlled replay helps isolate delay; closed-loop tests reveal how sensing decisions change later opportunities. Occupied and empty missions are both needed to assess missed reports and false outputs.

Validation should distinguish new trajectories in a familiar scene from transfer to a new environment. The pilot holds out missions within one San Francisco geometry. Holding out complete passages and scenes can limit overlap in backgrounds and viewing conditions between development and evaluation. Additional tests should vary sensor placement, target appearance, scattering assumptions, and processing load while keeping the modalities physically consistent. A building that hides a UAV from a camera may also alter its radio propagation. Modeling these effects together preserves that common cause. Such tests would identify which fusion benefits transfer and which depend on the scene and observation models.

\section{Conclusion}
Multimodal ISAC brings complementary observations into sensing, communication, and control decisions. This article develops three tests for useful information. It presents a consistent optical--radio simulation workflow. A UAV tracking case study illustrates the roles of visibility, timing, calibration, and resource cost. These principles suggest three broader research directions.

\begin{samepage}
\textbf{Physical world models.} A shared model could connect radio propagation, visual appearance, geometry, and motion. It could infer hidden states from their different physical effects. The challenge is to retain plausible explanations when evidence is incomplete. Confidence should reflect shared errors and show when another observation would help.\par
\end{samepage}

\begin{samepage}
\textbf{Cooperative sensing and action.} Networks, vehicles, robots, and infrastructure could coordinate where, when, and how to observe. One agent might seek a better viewpoint. Another could adapt its waveform or processing priority. The group would need to share useful knowledge. Its choices would depend on communication constraints and the common task.\par
\end{samepage}

\begin{samepage}
\textbf{Simulation--reality feedback.} Continuously updated models could compare sensing and control actions before deployment. Real observations could then reveal errors in the simulated environment. Closing this loop would require tracking how those errors affect decisions. Model confidence would also need to remain meaningful as scenes, sensors, and tasks change.\par
\end{samepage}

\newpage
Looking ahead, multimodal ISAC could help ground the next era of physical artificial intelligence. Networks and autonomous machines, such as robots, could share world models and seek timely, reliable evidence at an acceptable cost. Digital twins could help them explore possible actions. The exciting prospect is a shared cycle of perception, reasoning, and action.